\documentclass{article}
\usepackage{packages}
\usepackage{macros}

\newif\ifnotes \notestrue   

\title{On Sparsity Gaps in Symmetric Polynomial Factors}

\author{%
    Vishwas Bhargava\thanks{%
        Department of Computer Science and Engineering,
        IIT Bombay, India.
        Email: \texttt{vishwas@cse.iitb.ac.in}.%
    }
    \qquad
    Ivan Hu\thanks{%
        Department of Computer Sciences,
        University of Wisconsin--Madison, USA.
        Emails: \texttt{ilhu@wisc.edu},
        \texttt{amshaaban@wisc.edu}.%
    }
    \qquad
    Ahmed Shaaban\footnotemark[2]
}

\date{\today}

\begin{document}

\maketitle

\begin{abstract}
    For a field of characteristic $0$, we construct a family of polynomials $f$ of individual degree $d$ and sparsity $s$ with a factor $g$ of sparsity $s^{\Omega(d^{1/3}/\log d)}$, improving on the previous best bound of $s^{\Omega(\log d)}$ in characteristic $0$. Interestingly, the factor $g$ has a symmetric Newton polytope. This is precisely the setting in which stronger upper bounds on factor sparsity are known: Bisht and Saxena (FSTTCS'22) showed that the sparsity of $g$ is at most $s^{O(d^2\log d)}$ in this case, as opposed to the general bound of $s^{O(d^2\log n)}$ due to Bhargava, Saraf and Volkovich (FOCS'18, J.\ ACM'20).

    We further show that even in this symmetric setting, over any field, the sparsity of $g$ cannot exceed $s^{O(d)}$ whenever either $f$ or $g$ has a symmetric Newton polytope, improving the bound of Bisht and Saxena from $s^{O(d^2\log d)}$ to $s^{O(d)}$.
\end{abstract}

\section{Introduction}

A major question in algebraic complexity is determining if some algebraic circuit class is closed under factoring. Specifically, if $f\in \FF[x_1,\dots,x_n]$ is efficiently computable in some class $\mathcal{C}$, is every factor of $f$ also efficiently computable in $\mathcal{C}$? A seminal work by Kaltofen \cite{Kal89} showed that for any degree-$d$ polynomial $f\in \FF[x_1,\dots,x_n]$ computable by an algebraic circuit of size $s$, every factor of $f$ can be computed by an algebraic circuit of size $\poly(n,d,s)$. In other words, algebraic circuits are closed under factoring. Further developments have shown that most reasonably powerful algebraic models are closed under factoring, such as algebraic branching programs \cite{ST21}, formulas, and constant-depth circuits \cite{BKR+26}.

On the flip side, there are weaker models of algebraic computation which are known to not be closed under factoring. The \emph{sparsity} of $f$, which we write $\|f\|$, is equal to the number of terms used when writing $f$ as a linear combination of monomials. It is known that sparsity is not closed under factoring \cite{vzGK85}. Recent work has established that the model of read-once oblivious algebraic branching programs is also not closed under factoring \cite{AAD+26, HvM26}.

Although we know of examples where a polynomial $f$ has a factor $g$ of significantly higher sparsity, it is not yet fully understood how large the gap between $\|f\|$ and $\|g\|$ can be. \cite{BSV20} showed that if $f$ has individual degree $d$, the sparsity of any factor can be at most $\|f\|^{O(d^2\log n)}$. By comparison, the best known lower bound for general fields is sparsity $\|f\|^{\Omega(\log d)}$ via the following example.
\begin{example}[\cite{vzGK85}]
    \label{ex:vzGK}
    Consider the polynomial $f(x_1,\dots,x_n) = \prod_{i=1}^{n} (x_i^d-1)$ and its factor $g(x_1,\dots,x_n) = \prod_{i=1}^{n} (x_i^{d-1}+\dots+1)$. Observe that $\|f\|=2^n$, while $\|g\|=d^n=\|f\|^{\Omega(\log d)}$.
\end{example}
One can in fact achieve a significantly larger gap of $\|f\|^{\Omega(d)}$ if one assumes $\Char(\FF)$ is the degree of $f$, by using the Frobenius action. This phenomenon was observed by \cite{Vol15} in the context of squaring polynomials, although we state the form given by \cite{BSV20} in the context of factoring.
\begin{example}[\cite{BSV20}] 
    \label{ex:frobenius}
    Let $\Char(\FF)=d$, where $d$ is a prime. Consider the polynomial $f(x_1,\dots,x_n)=x_1^d+\dots+x_n^d$ and its factor $g(x_1,\dots,x_n)=(x_1+\dots+x_n)^{d-1}$. We have that $\|f\|=n$ while $\|g\|=\binom{n+d-2}{d-1}\ge (\frac{n}{d-1})^{d-1}$, since every multinomial coefficient in $g$ is not divisible by $d$.
\end{example} 

Improvements on the general bound given by \cite{BSV20} would yield consequences for several algorithms involving sparse polynomials \cite{BV25}.

The key idea for the upper bound of $\|f\|^{O(d^2\log n)}$ by \cite{BSV20} is the \emph{Newton polytope} of a polynomial. In the restricted setting when the Newton polytope of either $f$ or its factor is symmetric, \cite{BS22} proved an upper bound of $\|f\|^{O(d^2\log d)}$, eliminating the dependence on $n$ in the exponent. Note that in both \Cref{ex:vzGK} and \Cref{ex:frobenius}, the polynomials and their factors have symmetric Newton polytopes.

\subsection{Our Results}

Our first result is showing that in $\Char(\FF)=0$, there exists a family of polynomials with a much larger gap between the sparsity of a polynomial and its factors. More specifically, we increase the gap from $||f||^{\Omega(\log d)} $ in Example \ref{ex:vzGK}, the previously best known example in characteristic 0, to $||f||^{\Omega(d^{1/3}/\log d)}$. Furthermore, the factor $g$ has symmetric polytope in our construction. The specific statement of the theorem is given in \Cref{theorem:alternant-construction}.

\begin{theorem}
    \label{thm:sparsity-lower-bound}
    Let $\Char(\FF)=0$. For infinitely many integers $n\ge 1$, there exists an integer $d(n)=\Theta(n)$ and a polynomial $f\in \FF[x_1,\dots,x_n]$ of individual degree $d$ with a factor $g$ such that
    $$ \|g\|\ge \|f\|^{\Omega(d^{1/3}/\log d)}. $$
    Furthermore, $g$ has symmetric Newton polytope.
\end{theorem}
\begin{remark}
A notable feature of the construction in \Cref{thm:sparsity-lower-bound} is that the factor $g$ has \emph{symmetric support}: $\Supp(g)$ consists of all monomials of a fixed degree $\ell$ in the $n$ variables, so in particular $\Newt(g)$ is symmetric. This is exactly the regime in which factor sparsity is best understood. For general polynomials, the bound $\|f\|^{O(d^2\log n)}$ of \cite{BSV20} depends on the number of variables, and Bisht and Saxena \cite{BS22} showed that this dependence disappears when $\Newt(f)$ or $\Newt(g)$ is symmetric, giving $\|g\|\le \|f\|^{O(d^2\log d)}$. One could therefore hope that symmetry also keeps the gap small in characteristic zero, where the Frobenius phenomenon of \Cref{ex:frobenius} is unavailable and the only previously known example (\Cref{ex:vzGK}) gives $\|g\| = \|f\|^{\Theta(\log d)}$. \Cref{thm:sparsity-lower-bound} shows that this is not the case: even when the factor has symmetric support, the exponent must grow polynomially in $d$ over fields of characteristic zero.

\end{remark}

Building on this, we revisit the symmetric setting from the upper-bound side. Our second result improves the $\|f\|^{O(d^2\log d)}$ bound of \cite{BS22}, over all fields, whenever either the polynomial or its factor has a symmetric Newton polytope (cf.\ \cite[Theorem~1.5 and Theorem~4.6]{BS22}).

\begin{restatable}{theorem}{SparsityUpperBound}
    \label{thm:sparsity-upper-bound}
    Suppose $f\in \FF[x_1,\dots,x_n]$ is a polynomial of individual degree $d$ with a factor $g$. If either $f$ or $g$ has a symmetric Newton polytope, then
    $$ \|g\|\le (d+1)\|f\|^{O(d)}. $$
\end{restatable}

Since our argument is field oblivious,  \Cref{ex:frobenius} shows that this bound is asymptotically optimal for fixed $d$ over general fields. In characteristic $0$, the right exponent is known to lie between $\Omega(d^{1/3}/\log d)$ and $O(d)$.

\subsection{Proof Ideas}

 For \Cref{thm:sparsity-lower-bound} our construction is based on the identity by \cite{Mac95}:
$$
  a_{\vec{\lambda}}(z_1, \ldots, z_r) = V_r(z_1, \ldots, z_r) \cdot h_\ell(z_1, \ldots, z_r),
  \qquad \vec{\lambda} = (\ell + r - 1, r - 2, \ldots, 0),
$$
where $a_{\vec{\lambda}} =\det\bigl[z_i^{\lambda_j}\bigr]_{i,j \in [r]}$ has only $r!$ monomials, $V_r$ is the Vandermonde determinant, and $h_\ell$ is the complete homogeneous polynomial of degree $\ell$. However, with only $r$ variables this sparsity gap is small, so we replace each $z_i$ by a
sum $L_i$ of $q$ fresh variables and set $f = a_{\vec{\lambda}}(L_1, \ldots, L_r)$ and
$g = h_\ell(L_1, \ldots, L_r)$. Since $\mathrm{char (\mathbb{F})} = 0$, $g$ contains every monomial of degree $\ell$ in all $rq$ variables, whereas in each of the $r!$ terms of $f$ the high power
$L_i^{\lambda_1}$ involves only $q$ variables. Finally, an appropriate choice of parameters yields $||g|| = ||f||^{ \Omega(d^{1/3} / \log d )} $ where $d$ is the individual degree of $f.$

For \Cref{thm:sparsity-upper-bound}, we follow along similar lines as \cite{BS22}, but with significant refinements to each step of the proof. We use their concept of the \emph{min-entropy} of a vector, which in this paper we call the \emph{outlier-count}. This outlier-count is the number of coordinates that differ from the most common value that appears in the coordinates. We show that if a symmetric polytope has few vertices, then all points in the polytope, including interior points, must have low outlier-count, which then bounds the total number of points in the polytope.

\section{Preliminaries}

Logarithms are base $2$ by default, and natural logarithms are written as $\ln$. For $f\in \FF[x_1,\dots,x_n]$, the \emph{support} $\Supp(f)\subseteq \ZZ^n$ of a polynomial is the set of all $(d_1,\dots,d_n)\in \ZZ^n$ such that the monomial $x_1^{d_1}\dots x_n^{d_n}$ has nonzero coefficient in $f$. The sparsity of a polynomial, $\|f\|$, is equal to $\left|\Supp(f)\right|$.

\subsection{Newton Polytopes and Symmetry}

We define the concept and basic properties of Newton polytopes. A polytope $P$ is defined by the convex hull of a finite set of points $\vec{x}_1,\dots,\vec{x}_m\in \RR^n$. Specifically,
$$ P \doteq \{\lambda_1\vec{x}_1+\dots+\lambda_m\vec{x}_m \mid \lambda_1,\dots,\lambda_m\ge 0, \lambda_1+\dots+\lambda_m=1\}. $$
The vertices of $P$ consist of all points in $P$ that cannot be written as a convex combination of other points in $P$. Specifically, $\vec{v}\in P$ is a vertex if there do not exist $\vec{u},\vec{w}\in P\setminus \{\vec{v}\}$ such that $\vec{v}=t\vec{u}+(1-t)\vec{w}$ for some $0<t<1$. Any polytope has a finite number of vertices, and it is a basic fact that a polytope is the convex hull of its vertices.

For $f\in \FF[x_1,\dots,x_n]$, let $\Newt(f)\subseteq \RR^n$ be the \emph{Newton polytope} of $f$, that is, the convex hull of $\Supp(f)$, and let $V(f)$ be the vertices of $\Newt(f)$.

We now give an overview of some basic properties about Newton polytopes.

\begin{definition}
For two polytopes $P,Q$, define the \emph{Minkowski sum} $P+Q=\{\vec{u}+\vec{v}:\vec{u}\in P, \vec{v}\in Q\}$.
\end{definition}

\begin{proposition}[\cite{Ost99}]
    If $f=gh$, then $\Newt(f)=\Newt(g)+\Newt(h)$.
\end{proposition}

This fundamental property allows us to derive the following two facts that we use.

\begin{proposition}[\cite{BSV20}, Proposition~3.2]
    \label{prop:vertices-of-factors}
    If $g$ divides $f$, then $|V(f)|\ge |V(g)|$. In particular, $\|f\|\ge |V(g)|$.
\end{proposition}

\begin{proposition}[\cite{BS22}, Observation~4.7]
    \label{prop:factor-sparsity-to-interior}
    If $g$ divides $f$, then $\|g\|\le \left|\Newt(f)\cap \ZZ^n\right|$.
\end{proposition}

For $\vec{v}\in \RR^n$ and a permutation $\sigma:[n]\to [n]$, we write $\sigma(\vec{v}) = (v_{\sigma(1)},\dots,v_{\sigma(n)})$. We say that a set $S\subseteq \RR^n$ is \emph{symmetric} if for every $\vec{v}\in S$ and $\sigma:[n]\to [n]$, we have $\sigma(\vec{v})\in S$. We say that $f$ has a \emph{symmetric polytope} if $\Newt(f)$ is symmetric.

\begin{fact} 
    \label{prop:permuting-vertices}
    Let $P$ be a symmetric polytope with vertices $V$. Then $V$ is a symmetric set.
\end{fact}

\section{An Improved Lower Bound in Characteristic Zero}

In this section, we show that in characteristic zero, factors of sparse polynomials can be much denser than in the standard example of \cite{vzGK85}.  Throughout this section, let $\mathbb{F}$ be a field of
characteristic $0$. We have the following theorem:

\begin{theorem}
\label{theorem:alternant-construction}
For every integer $m \geq 3$, there are explicit polynomials $f, g \in \FF[x_1, \dots, x_n]$ in $n = m^3$ variables, with integer coefficients, such that $g$ is a factor of $f$, $\log \|f\| = \Theta(m^2 \log(m))$, and $\log \|g\| = \Theta(m^3)$. Furthermore, the individual degree of $f$ is $d = m^3 + m - 1$. Consequently, we have $$\|g\| = \|f\|^{\Theta(d^{1/3}/\log(d))}.$$
Furthermore, $g$ has a symmetric polytope.
\end{theorem}

\subsection{Alternant Polynomials}

\begin{definition}[alternant polynomial]
For a sequence of integers $\vec{\lambda} = (\lambda_1,\dots,\lambda_r)$ with $\lambda_1 > \lambda_2 > \dots > \lambda_r \geq 0$, we define the \emph{alternant polynomial} 
$$ a_{\vec{\lambda}}(z_1,\dots,z_r) \doteq \det \begin{bmatrix} z_1^{\lambda_1} & z_1^{\lambda_2} & \cdots & z_1^{\lambda_r} \\
z_2^{\lambda_1} & z_2^{\lambda_2} & \cdots & z_2^{\lambda_r}\\
\vdots & \vdots & \ddots & \vdots \\
z_r^{\lambda_1} & z_r^{\lambda_2} & \cdots & z_r^{\lambda_r}
\end{bmatrix}. $$
\end{definition}

For $\vec{\lambda} = ( r - 1, r-2, \dots, 0) $, the alternant $a_{\vec{\lambda}}(z_1, \dots, z_r) = \prod_{1 \leq i < j \leq r} (z_i - z_j)$ is the standard Vandermonde determinant. We denote $V_r(z_1, \dots, z_r) \doteq \prod_{1 \leq i < j \leq r} (z_i - z_j)$. One can observe that $z_i-z_j$ always divides $a_{\vec{\lambda}}$, so it is a standard fact of symmetric functions that $V_r$ divides $a_{\vec{\lambda}}$ for any $\vec{\lambda}$. The quotient $a_{\vec{\lambda}}/V_r$ is known as a Schur polynomial or Schur function \cite[(3.1)]{Mac95}.

Let $h_{\ell}(z_1,\dots,z_r)=\sum_{d_1+\dots+d_r=\ell} z_1^{d_1}\cdots z_r^{d_r}$ be the complete homogeneous polynomial of degree $\ell$. 

\begin{lemma}[\cite{Mac95}, (3.9)]
\label{lemma:alternant_factorization}
Let $\ell \geq 0$ and $\vec{\lambda} = (\ell + r - 1, r - 2, r - 3, \dots, 0 )$. Then 
$$ a_{\vec{\lambda}}(z_1, \dots, z_r) = V_r(z_1, \dots, z_r) h_{\ell}(z_1, \dots, z_r).$$
\end{lemma}

\begin{proof}
By cofactor expansion, we can write $$ a_{\vec{\lambda}}(z_1, \dots,z_r)
=
\sum_{i=1}^{r}
(-1)^{i+1} z_i^{\ell+r-1}
V_{r-1}(z_1,\ldots,\widehat{z_i},\ldots,z_r).
$$
Here, $\widehat{z_i}$ means we are not including $z_i$ as an argument.

Thus, we have that $$ \frac{a_{\vec{\lambda}} (z_1, \dots, z_r)}{V_r(z_1, \dots, z_r)} = \sum_{i = 1}^r \frac{z_i^{\ell + r - 1}}{\prod _{j \neq i} (z_i - z_j)}.$$

It remains to show that the sum on the right hand side is $h_\ell(z_1, \dots, z_r)$. Let $t$ be a new variable. It is sufficient to show that
$$
\prod_{j=1}^r \frac{1}{1 - z_j t} = \sum_{i=1}^r \frac{z_i^{r-1}}{(1 - z_i t) \prod_{j \neq i} (z_i - z_j)}
$$
as formal power series in $t$ over $\mathbb{F}(z_1, \cdots, z_r)$, since after expanding each $(1 - z_i t)^{-1} = \sum_{\alpha \geq 0} z_i^\alpha t^\alpha$, the coefficient of $t^\ell$ on the left is $\sum_{\alpha_1 + \dots + \alpha_r = \ell} z_1^{\alpha_1} \dots z_r^{\alpha_r} = h_\ell(z_1, \dots, z_r)$, and the coefficient of $t^\ell$ on the right is $\sum_{i=1}^r z_i^{\ell+r-1} / \prod_{j \neq i} (z_i - z_j)$. Multiplying both sides by $\prod_{j=1}^r (1 - z_j t)$, this is equivalent to
$$
1 = \sum_{i=1}^r z_i^{r-1} \prod_{j \neq i} \frac{1 - z_j t}{z_i - z_j}.
$$
The sum is a polynomial in $t$ of degree at most $r-1$. Fix $k \in [r]$ and set $t = 1/z_k$. Then every term with $i \neq k$ vanishes since it contains the factor $1 - z_k t$, and the term with $i = k$ is
$$
z_k^{r-1} \prod_{j \neq k} \frac{1 - z_j / z_k}{z_k - z_j} = z_k^{r-1} \prod_{j \neq k} \frac{1}{z_k} = 1.
$$
Therefore, both sides are polynomials in $t$ of degree at most $r-1$ that agree at the $r$ distinct points $1/z_1, \dots, 1/z_r$, so they are equal.
\end{proof}

\subsection{Linear Substitution}

Fix $ q \geq 1$. For every $i \in [r]$ we introduce $q$ disjoint variables $x_{i,1}, \dots, x_{i,q}$. Let $L_i = x_{i,1} + \dots + x_{i,q}$ and let $\mathcal{L} = (L_1, \dots, L_r).$ We have the following lemma:

\begin{lemma}
\label{lemma:sparsity_count}

For $\vec{\lambda} = (\ell + r - 1, r -2, \dots, 0) $ we have that $$\| a_{\vec{\lambda}} (L_1, \dots, L_r) \| = r! \prod_{i = 1 }^r  \binom{\lambda_i + q - 1}{q - 1} \qquad \text{and} \qquad 
\|h_{\ell}(L_1, \dots, L_r)\| = \binom{ \ell + rq - 1}{rq - 1}.$$
Furthermore, $h_{\ell}(L_1,\dots,L_r)$ has a symmetric polytope.
\end{lemma}

\begin{proof}
By the multinomial theorem, we have that $L_i^k$ is the sum of all monomials of degree $k$ in $x_{i,1}, \dots, x_{i,q}$, and each monomial has a positive integer coefficient. Since $\FF$ has characteristic $0$, these coefficients are nonzero, so $\|L_i^k\| = \binom{k + q - 1}{q - 1}$.

By definition we have that $$a_{\vec{\lambda}}(L_1, \dots, L_r) = \sum_{\sigma \in S_r} \text{sgn}(\sigma) L_1^{\lambda_{\sigma(1)}} \cdots L_r^{\lambda_{\sigma(r)}}.$$ Fix $\sigma \in S_r$. Since $L_1, \dots, L_r$ are in disjoint sets of variables, we have that $$\|L_1^{\lambda_{\sigma(1)}} \dots L_r^{\lambda_{\sigma(r)}}\| = \prod_{i=1}^r \binom{\lambda_{\sigma(i)} + q - 1}{q - 1} = \prod_{i=1}^r \binom{\lambda_i + q - 1}{q - 1}.$$ Moreover, in every monomial of this product the total degree in $x_{i,1}, \dots, x_{i,q}$ is $\lambda_{\sigma(i)}$, for each $i \in [r]$. Since $\lambda_1 > \lambda_2 > \dots > \lambda_r$, these degrees determine $\sigma$, so the $r!$ products have pairwise disjoint supports and no cancellation occurs. Summing over $\sigma \in S_r$ gives the first formula.

For the second formula, note that $h_{\ell}(L_1, \dots, L_r) = \sum_{\alpha_1 + \dots + \alpha_r = \ell} L_1^{\alpha_1} \cdots L_r^{\alpha_r}$. Every monomial of degree $\ell$ in the $rq$ variables $x_{i,j}$ appears in this sum with a positive integer coefficient, which is nonzero in $\FF$, and no other monomials appear. So $\|h_{\ell}(L_1, \dots, L_r)\|$ is the number of such monomials, which is $\binom{\ell + rq - 1}{rq - 1}$. Also, since $\Supp(h_{\ell}(L_1, \dots, L_r))$ consists of all degree $\ell$ monomials, the Newton polytope is symmetric.
\end{proof}

\begin{proof}[Proof of Theorem \ref{theorem:alternant-construction}]
We use the construction outlined in Lemma \ref{lemma:sparsity_count} with $r = m$ and $q = m^2$, so that there are $n = m^3$ variables $x_{i,j}$. Let $\vec{\lambda} = (m^3 + m - 1, m - 2, \dots, 0)$, and let $f = a_{\vec{\lambda}}(L_1, \dots, L_m)$ and $g = h_{m^3}(L_1, \dots, L_m)$. Both have integer coefficients, and by \Cref{lemma:alternant_factorization} with $\ell = m^3$ we have that $f = g \cdot V_m(L_1, \dots, L_m)$, so $g$ is a factor of $f$. Furthermore, every monomial of $f$ comes from one of the products $L_1^{\lambda_{\sigma(1)}} \dots L_m^{\lambda_{\sigma(m)}}$, which has degree at most $\lambda_1$ in each variable. So the individual degree of $f$ is at most $\lambda_1 = m^3 + m - 1 = d$.

It remains to estimate the sparsities. By \Cref{lemma:sparsity_count} we have that $$\|g\| = \binom{2m^3 - 1}{m^3 - 1} \qquad \text{and} \qquad s = \|f\| = m! \prod_{i = 1}^m \binom{\lambda_i + m^2 - 1}{m^2 - 1}.$$
We use the standard estimates $(N/k)^k \leq \binom{N}{k} \leq N^k$ and $\binom{N}{k} \leq 2^N$. Since $(2m^3 - 1)/(m^3 - 1) \geq 2$, we have that $2^{m^3 - 1} \leq \|g\| \leq 2^{2m^3}$, so $\log \|g\| = \Theta(m^3)$. For $s$, the factor with $i = 1$ already gives $$s \geq \binom{m^3 + m^2 + m - 2}{m^2 - 1} \geq \left(\frac{m^3}{m^2}\right)^{m^2 - 1} = m^{m^2 - 1}.$$
For the upper bound, note that $\lambda_i + m^2 - 1 \leq m^4$ for every $i$. So it follows that $$\binom{\lambda_1 + m^2 - 1}{m^2 - 1} \leq m^{4m^2} \qquad \text{and} \qquad \binom{\lambda_i + m^2 - 1}{m^2 - 1} = \binom{\lambda_i + m^2 - 1}{\lambda_i} \leq m^{4\lambda_i} \quad \text{for } i \geq 2.$$
Since $\lambda_2 + \dots + \lambda_m \leq m^2$ and $m! \leq m^{m^2}$, we have that $s \leq m^{9m^2}$. Thus, $\log(s) = \Theta(m^2 \log(m))$.

Finally, $\log \|g\| / \log(s) = \Theta(m / \log(m))$. Since $m^3 \leq d \leq 2m^3$, we have that $m = \Theta(d^{1/3})$ and $\log(m) = \Theta(\log(d))$, so
\begin{equation*}
    \|g\| = s^{\log \|g\| / \log(s)} = s^{\Theta(d^{1/3}/\log(d))}. \qedhere
\end{equation*}
\end{proof}

\section{An Improved Upper Bound for Factors with Symmetric Newton Polytopes}

In this section, we prove \Cref{thm:sparsity-upper-bound} and improve on the bound given by \cite{BS22} that any factor of a polynomial $f$ with symmetric polytope has sparsity at most $\|f\|^{O(d^2\log d)}$.
The main concept used in \cite{BS22} is the \emph{min-entropy} of a vector, which is determined by how often the most frequent coordinate appears; we call it the \textit{outlier-count} in this paper. Their argument has three main steps. First, any vector with a high outlier-count has many distinct permutations. So if $\Newt(f)$ is symmetric and has few vertices, then all vertices of $\Newt(f)$ have low outlier-count. Second, by a polytope outlier-count theorem \cite[Theorem~1.6]{BS22}, one can argue that as a result, all integer interior points in $\Newt(f)$ have low outlier-count. Third, one can bound the total number of points of low outlier-count in $\{0,\dots,d\}^n$, thus bounding the number of integer points in $\Newt(f)$. Overall, the number of vertices bounds the number of interior points.

Our argument follows the same overall framework as \cite{BS22}, but we achieve improved parameters on each step to achieve an exponent of $O(d)$ over all fields, improving on $O(d^2\log d)$. This exponent is optimal for generic fields. Most of the asymptotic improvements come from \Cref{lemma:vertices-to-min-entropy}, where we improve on their lower bound of $|V|>2^{\delta/2d}$. Further improvement comes from careful counting in \Cref{lemma:min-entropy-polytope-bound}.

\begin{definition}[outlier-count, mode]
    For $\vec{v}\in \ZZ^n$, define the \emph{outlier-count} of $\vec{v}$ to be the minimum $\delta$ such that some value appears in $n-\delta$ coordinates of $\vec{v}$, in other words, the number of coordinates of $\vec{v}$ that differ from its most frequent value. Any value that appears $n-\delta$ times in $\vec{v}$ is a \emph{mode} of $\vec{v}$. A set $S\subseteq \ZZ^n$ has $\delta$-outlier-count if the maximum outlier-count of any element in $S$ is $\delta$.
\end{definition}

First, we give a refined version of \cite[Lemma 4.2]{BS22}, which shows that small symmetric sets must have low outlier-count. The bound given by \cite[Lemma 4.2]{BS22} is equivalent to $|V|>2^{\delta/2d}$, which is much weaker than our bounds. Furthermore, our bound does not depend on $d$.

\begin{lemma}
    \label{lemma:vertices-to-min-entropy}
    Suppose $V$ is a symmetric $\delta$-outlier-count set. Then $|V|\ge \binom{n}{\delta}\ge (\frac{n}{\delta})^{\delta}$ and $|V|\ge 2^{\delta}$.
\end{lemma}

\begin{proof}
    Let $\vec{v}\in V$ have outlier-count $\delta$. Suppose there are $m$ distinct values appearing in the coordinates of $\vec{v}$ with frequencies $n-\delta=  k_1\ge \dots \ge k_m\ge 1$.  Since $V$ is symmetric, $\sigma(\vec{v}) \in V$ for all permutations $\sigma$. Counting the number of distinct points obtained from permuting the coordinates, we can bound $|V|$ with a multinomial coefficient:
    $$ |V|\ge \binom{n}{k_1,\dots,k_m} = \frac{n!}{k_1!\cdot\cdots\cdot k_m!}. $$
    For the first inequality, we can see that $\binom{n}{k_1,\dots,k_m}\ge \binom{n}{k_1}=\binom{n}{\delta}$. For the second inequality, let $s_i=k_1+\dots+k_i$ for $i\in [m]$. We can rewrite the multinomial coefficient and bound:
    $$ |V|\ge \prod_{i=2}^{m} \binom{s_i}{k_i} \ge \prod_{i=2}^{m} \left(\frac{s_i}{k_i}\right)^{k_i} \ge \prod_{i=2}^{m} 2^{k_i} = 2^{\delta}. $$
    The inequality $s_i/k_i\ge 2$ is true for $i\ge 2$, since $s_i\ge k_1+k_i\ge 2k_i$.
\end{proof}

Second, we improve the polytope outlier-count theorem given by \cite[Theorem~1.6]{BS22}. We improve the upper bound from $2d\delta$ down to $d\delta$, which is tight.

\begin{lemma}[polytope outlier-count]
    \label{lemma:vertex-to-interior}
    Let $P$ be a polytope with vertices $V\subseteq \{0,\dots,d\}^n$. Suppose $V$ has $\delta$-outlier-count. Then every point $\vec{x}\in P\cap \ZZ^n$ has outlier-count $\le d\delta$.
\end{lemma}

\begin{proof}
    For any $\vec{x}\in \RR^n$, let $D(\vec{x}) = \min_{c\in \RR} \sum_{i=1}^{n} |x_i-c|$. Note that if $\vec{x}\in \ZZ^n$, we can choose $c$ to be an integer to minimize $\sum_{i=1}^{n} |x_i-c|$. Specifically, we choose $c$ to be the median (order statistic $\lfloor n/2\rfloor$) coordinate. We can see that if $\vec{v}\in \{0,\dots,d\}^n$ has outlier-count at most $\delta$, then $D(\vec{v})\le d\delta$. To see this, choose $c$ to be a value that appears in $n-\delta$ entries of $\vec{v}$; for $\delta$ entries, $|x_i-c|\le d$, while for $n-\delta$ entries, $|x_i-c|=0$. 
    
    We now show that $D$ is convex. It is enough to show that for any $\vec{x}_1,\vec{x}_2\in \RR^n$ and $0\le t\le 1$, we have that $D(t\vec{x}_1+(1-t)\vec{x}_2)\le tD(\vec{x}_1)+(1-t)D(\vec{x}_2)$. Let $c_1=\arg\min_{c} \sum_{i=1}^{n} |x_{1i}-c|$ and define $c_2$ similarly. Let $\vec{y}=t\vec{x}_1+(1-t)\vec{x}_2$ and $c=tc_1+(1-t)c_2$. By the triangle inequality,
    $$ D(\vec{y}) \le \sum_{i=1}^n |y_i-c| \le t\sum_{i=1}^{n}|x_{1i}-c_1| + (1-t)\sum_{i=1}^{n} |x_{2i}-c_2| = tD(\vec{x}_1) + (1-t)D(\vec{x}_2), $$
    which shows that $D$ is convex.

    Therefore, since $P$ is the convex hull of $V$, every point $\vec{x}\in P\cap \ZZ^n$ has $D(\vec{x})\le \max_{v \in V} D(v) \le  d\delta$. Let $c$ be the integer that minimizes $\sum_{i=1}^{n} |x_i-c|$. Since whenever $x_i\neq c$, we have $|x_i-c|\ge 1$, it must be the case that there are at most $d\delta$ indices for which $x_i\neq c$. Thus, $c$ appears at least $n-d\delta$ times in $\vec{x}$, meaning the outlier-count is at most $d\delta$.
\end{proof}

The bound of $d\delta$ is tight, as described in a remark by \cite{BS22}. To observe this, let $V=\{d \vec{e}_i\mid i\in [n]\}$, where $\vec{e}_i$ is the $i$th basis vector. $V$ has outlier-count $1$. We can see that $\sum_{i=1}^d \vec{e}_i$ is a convex combination of elements in $V$, and it has outlier-count $d$.

Our final step is bounding the number of interior integer points of a polytope given that the vertices have low outlier-count. This step is analogous to \cite[Theorem~4.4]{BS22}.

\begin{lemma}
    \label{lemma:min-entropy-polytope-bound}
    Let $P$ be a symmetric polytope with vertices $V\subseteq \{0,\dots,d\}^n$. Then 
    $$ |P\cap \ZZ^n|\le (d+1)|V|^{O(d)}. $$
\end{lemma}

\begin{proof}
    Let $N_r$ be the number of points in $\{0,\dots,d\}^n$ of outlier-count $r$. Consider the following counting process for constructing a point $\vec{x}\in \{0,\dots,d\}^n$: choose a mode $c\in \{0,\dots,d\}$, set $r$ coordinates to values not equal to $c$, and set the remaining coordinates to $c$. Each point in $\{0,\dots,d\}^n$ of outlier-count $r$ is counted at least once, although some points may be overcounted and some points with outlier-count less than $r$ may also be counted. Still,
    $$ N_r \le (d+1)\binom{n}{r}d^r. $$
    Suppose $V$ is a $\delta$-outlier-count set. By \Cref{lemma:vertex-to-interior}, every point in $P\cap \ZZ^n$ has outlier-count $\le d\delta$. Therefore, 
    $$ |P\cap \ZZ^n| \le (d+1)\cdot \sum_{r=0}^{\min(n,d\delta)} \binom{n}{r}d^r. $$
    In the edge case where $\delta=0$, every point in $P$ must have the same coordinate, so $|P\cap \ZZ^n|\le d+1$, so assume $\delta>0$.
    
    Let $\Delta=\min(n,d\delta)$. A standard estimate for binomial sums (\cite[Proposition~1.4]{Juk11}) allows us to bound:
    \begin{align*}
        |P\cap \ZZ^n| &\le (d+1) d^{\Delta}\cdot\sum_{r=0}^{\Delta} \binom{n}{r}\\
        &\le (d+1)\left(\frac{end}{\Delta}\right)^{\Delta}.
    \end{align*}
    The function $h(t) = (end/t)^t$ is increasing on the interval $(0,dn]$, since $(\ln h)'(t) = \ln(nd/t) \ge 0$ on $(0, dn]$. So $h(\Delta) \le h(d\delta)$, yielding
    $$ |P \cap \ZZ^n| \le  (d+1)e^{d\delta}\left(\frac{n}{\delta}\right)^{d\delta}. $$
    By \Cref{lemma:vertices-to-min-entropy}, $e^{d\delta} \le |V|^{d/\ln(2)}$ and $(n/\delta)^{d\delta} \le |V|^d$, which gives $|P \cap \ZZ^n| \le (d+1)|V|^{O(d)}$.
\end{proof}

\SparsityUpperBound*

\begin{proof}
    If $f$ has a symmetric polytope, we can use \Cref{prop:factor-sparsity-to-interior} and \Cref{lemma:min-entropy-polytope-bound}:
    \begin{equation*}
        \|g\|\le\left|\Newt(f)\cap \ZZ^n\right|\le (d+1)|V(f)|^{O(d)}\le (d+1)\|f\|^{O(d)}.
    \end{equation*}
    If $g$ has a symmetric polytope, we can use \Cref{lemma:min-entropy-polytope-bound} and \Cref{prop:vertices-of-factors}. Note that the individual degree of $g$ cannot be higher than the individual degree of $f$.
    \begin{equation*}
        \|g\|\le \left|\Newt(g)\cap \ZZ^n\right| \le (d+1) |V(g)|^{O(d)}\le (d+1) |V(f)|^{O(d)}\le (d+1)\|f\|^{O(d)}. \qedhere
    \end{equation*}
\end{proof}

\section*{Acknowledgements}

The authors are grateful to Anamay Tengse for helpful discussions throughout this work. Vishwas Bhargava would also like to thank Ramprasad Saptharishi for useful discussions on simplifying the Bisht-Saxena argument. 

\section*{AI Methodology}

The authors used AI tools (GPT-6 Astra) to find the proofs. AI tools were also used in proofreading and making suggestions on the quality of the exposition. The authors have checked all proofs in the paper for correctness and take full responsibility for this work.

\printbibliography

\end{document}